\documentclass[a4paper]{article}
\pdfoutput=1
\usepackage[ruled,vlined]{algorithm2e}
\usepackage{booktabs,tabularx,array}
\usepackage{graphicx,wrapfig}
\usepackage{lipsum}
\usepackage{amsmath,amssymb,mathrsfs}
\usepackage{hyperref}
\usepackage{url}
\usepackage{mathtools}
\usepackage{changepage}
\usepackage{multirow}
\usepackage{color}
\usepackage{epsfig,enumerate,amsmath,amsfonts,amssymb,amsthm,mathrsfs,ifpdf}
\usepackage{indentfirst,relsize}
\usepackage{setspace,graphicx}
\usepackage{latexsym}
\usepackage[all]{xy}
\usepackage[usenames,dvipsnames]{pstricks}
\usepackage{pst-grad} 
\usepackage{pst-plot} 
\usepackage[margin = 2.50cm]{geometry}
\usepackage{tikz}
\usetikzlibrary{arrows.meta,positioning,fit,calc,backgrounds}
\usepackage{enumitem}
\usepackage{float}

\usepackage[noend]{algpseudocode}

\newcommand{\remove}[1]{}

\newtheorem{theorem}{Theorem}
\newtheorem{lemma}[theorem]{Lemma}
\newtheorem{observation}[theorem]{Observation}
\newtheorem{definition}[theorem]{Definition}

\newcounter{mysubsub}[subsection]
\renewcommand{\themysubsub}{\thesubsection.\arabic{mysubsub}}

\newcommand{\bmysubsub}[1]{%
	\refstepcounter{mysubsub}%
	\par\medskip\noindent\textbf{\themysubsub\ #1}%
	\par\nobreak
	\begingroup\setlength{\parindent}{0pt}\ignorespaces%
}

\newcommand{\emysubsub}{%
	\endgroup%
}

\newcounter{appx}

\providecommand{\lvedhTS}{\operatorname{TS}}
\providecommand{\lvedhcap}{\operatorname{cap}_3}
\providecommand{\lvedhMerge}{\operatorname{Merge}}
\providecommand{\lvedhmin}{\operatorname{min}_{\bot}}
\providecommand{\lvedhgamma}{\gamma_{\mathrm{LVE}}}
\providecommand{\lvedhQ}{\mathcal Q_{\mathrm{red}}}
\providecommand{\lvedhQs}{\mathcal Q_{\mathrm{store}}}
\providecommand{\lvedhext}{\operatorname{ext}}

\usepackage{todonotes}
\usepackage[most]{tcolorbox}

\title{Liar's Vertex-Edge Domination on Distance-Hereditary and Chordal Bipartite Graphs}

\author{Debojyoti Bhattacharya\footnote{GITAM School of Science,
		Gandhi Nagar, Visakhapatnam 530045, Andhra Pradesh, India. email: debojyotiju19@gmail.com} \and 	Kamal Santra\footnote{Department of Mathematics,
		Indian Institute of Technology Guwahati,
		Guwahati 781039, Assam, India. email: kamal.santra@iitg.ac.in}}

\date{}

\begin{document}
	\maketitle
	
\begin{abstract}
	A set $S\subseteq V(G)$ is a liar's vertex-edge dominating set of a graph $G$ if every edge has at least two selected vertices in its closed neighbourhood and the union of the closed neighbourhoods of every two distinct edges contains at least three selected vertices. The problem asks for such a set of minimum cardinality. We study its complexity on distance-hereditary and chordal bipartite graphs. For distance-hereditary graphs, we give an explicit dynamic programming algorithm that finds a minimum set in $O(n+m)$ time, where $n$ and $m$ are the numbers of vertices and edges. The algorithm uses a binary decomposition tree and eleven coordinates that record witness counts capped at three. We prove that these profiles are exactly combined  under the three decomposition operations, give all transition formulas, and describe how to recover an optimal set. The linear bound has a fixed but large constant. For chordal bipartite graphs, we prove NP-completeness by a reduction from \textsc{Dominating Set}. The construction attaches a fixed tree to each vertex and satisfies the exact identity $\gamma_{\mathrm{LVE}}(G')=3n+\gamma(G)$. These results extend the known algorithmic and hardness results for liar's vertex-edge domination.

\noindent\textbf{keywords:} {Liar's vertex-edge domination, distance-hereditary graphs, chordal bipartite graphs, dynamic programming, NP-completeness.}
\end{abstract}


	\section{Introduction}
\label{sec:introduction}

Domination problems model the placement of resources that monitor or serve a network. In ordinary domination, each vertex must be selected or adjacent to a selected vertex. Vertex-edge domination instead asks selected vertices to monitor edges. A vertex monitors an edge when it is an endpoint of that edge or is adjacent to one of its endpoints. Thus, a vertex set $D$ is a vertex-edge dominating set if $D\cap(N_G[u]\cup N_G[v])\ne\emptyset$ for every edge $uv$. Vertex-edge domination goes back to the work of Peters~\cite{Peters1986} and was subsequently studied by Lewis~\cite{Lewis2007}, Boutrig et al.~\cite{BoutrigEtAl2016}, and others.

The liar's version adds redundancy to this monitoring requirement. In the motivating communication-network model, vertices represent devices, edges represent communication channels, and a selected vertex is a sentinel that monitors the channels incident with its closed neighbourhood. A faulty report may identify a channel other than the damaged one. Bhattacharya and Paul~\cite{BhattacharyaPaul2024} introduced liar's vertex-edge domination to study monitoring under this type of reporting error. The definition requires at least two sentinels for each edge and at least three sentinels collectively for each pair of distinct edges. The second requirement is essential: requiring two witnesses for every edge alone allows two different edges to depend on exactly the same two selected vertices.

More precisely, write $N_G[e]=N_G[u]\cup N_G[v]$ for an edge $e=uv$. A set $S\subseteq V(G)$ is a liar's vertex-edge dominating set if $|S\cap N_G[e]|\ge2$ for every edge $e$, and $|S\cap(N_G[e]\cup N_G[f])|\ge3$ for every two distinct edges $e,f$. We denote the minimum size of such a set by $\gamma_{\mathrm{LVE}}(G)$. The optimization problem is to find a set that attains this minimum. Its decision version asks whether $\gamma_{\mathrm{LVE}}(G)\le k$ for a given integer $k$.

Bhattacharya and Paul~\cite{BhattacharyaPaul2024} proved that the decision problem is NP-complete on chordal graphs and on bipartite graphs. They also gave a linear-time algorithm for trees, approximation algorithms, and inapproximability results. Their later work on subclasses of chordal graphs gives linear-time algorithms for block graphs and proper interval graphs, together with NP-completeness on undirected path graphs~\cite{BhattacharyaPaulChordal2026}. They also established NP-completeness and a polynomial-time approximation scheme for unit disk graphs~\cite{BhattacharyaPaulUnitDisk2026}. These results show that complexity strongly depends on the structure of the graph class. 

We consider distance-hereditary graphs and chordal bipartite graphs. Distance-hereditary graphs are those in which every connected induced subgraph preserves the distances between its vertices. They admit a binary decomposition by true-twin, false-twin, and attachment operations. This decomposition has been used for several domination problems~\cite{ChangHsiehChen1997,LinKuHsu2020,MuLin2024}. It provides a natural setting for extending a tree algorithm, but the pair condition creates an additional difficulty. Two edges may lie in different parts of the decomposition, may acquire witnesses when those parts are joined, or may both be created by a join. A partial solution therefore needs to record more than the number of selected vertices at the interface.

Chordal bipartite graphs are bipartite graphs with no induced cycle of length greater than four. Hardness on general bipartite graphs does not by itself imply hardness on this subclass. Ordinary \textsc{Dominating Set} remains NP-complete on chordal bipartite graphs~\cite{MullerBrandstadt1987}. We use this result as the starting point for a reduction that preserves the class by attaching trees.

\paragraph{Our contributions.}
We establish the following two results.
\begin{enumerate}
	\item We give an explicit $O(n+m)$-time algorithm for minimum liar's vertex-edge domination on distance-hereditary graphs. For each node of a binary decomposition tree, the algorithm records eleven minima of witness counts, capped at three. These coordinates contain sufficient information for every transition. We prove the merge rule, give complete recurrences, and recover a minimum set by following the stored choices. There are at most $C=4^{11}$ profiles at a node, and the more explicit time bound is $O(C^2n+m)$. Thus, the result is a theoretical linear-time bound with a large constant.
	\item We prove that the decision problem is NP-complete on chordal bipartite graphs. For a graph $G$ with $n$ vertices, the reduction adds five vertices and five edges at every original vertex. The resulting graph $G'$ satisfies $\gamma_{\mathrm{LVE}}(G')=3n+\gamma(G)$, where $\gamma(G)$ is the ordinary domination number. The lower bound follows by extracting a dominating set directly from any feasible liar's vertex-edge dominating set.
\end{enumerate}

Section~\ref{sec:preliminaries} introduces the notation and basic observations. Section~\ref{lvedh:sec:lvedh} presents the distance-hereditary algorithm and its analysis. Section~\ref{sec:hardness} proves NP-completeness on chordal bipartite graphs. Section~\ref{sec:conclusion} concludes the paper.

\section{Preliminaries}
\label{sec:preliminaries}

All graphs are finite, simple, and undirected. For a graph $G=(V,E)$, let $n=|V|$ and $m=|E|$. The open neighbourhood of a vertex $v$ is $N_G(v)=\{u\in V:uv\in E\}$, and its closed neighbourhood is $N_G[v]=N_G(v)\cup\{v\}$. For an edge $e=uv$, its closed neighbourhood is $N_G[e]=N_G[u]\cup N_G[v]$. For $U\subseteq V$, the graph $G[U]$ is the subgraph induced by $U$. We omit the subscript $G$ when the graph is clear. A vertex with no neighbour is isolated. A dominating set of $G$ is a set $D\subseteq V$ such that $D\cap N_G[v]\ne\emptyset$ for every $v\in V$. Its minimum cardinality is $\gamma(G)$.

The distance between two vertices in the same component is the minimum number of edges in a path joining them. A graph is \emph{distance-hereditary} if, for every connected induced subgraph $H$ and every $u,v\in V(H)$, the distance between $u$ and $v$ in $H$ equals their distance in $G$. A graph is \emph{chordal bipartite} if it is bipartite and has no induced cycle of length at least six.

\begin{definition}
	A set $S\subseteq V(G)$ is a \emph{liar's vertex-edge dominating set} if it satisfies both of the following conditions:
	\begin{enumerate}
		\item $|S\cap N_G[e]|\ge2$ for every $e\in E(G)$;
		\item $|S\cap(N_G[e]\cup N_G[f])|\ge3$ for every pair of distinct edges $e,f\in E(G)$.
	\end{enumerate}
	The minimum cardinality of such a set is denoted by $\gamma_{\mathrm{LVE}}(G)$.
\end{definition}

A selected vertex that belongs to one of the neighbourhoods in the definition is called a \emph{witness}. We occasionally write $W_S(e)=S\cap N_G[e]$ for the witness set of an edge. The second condition concerns the size of a union, so a selected vertex witnessing both edges is counted only once. The edges being compared must be distinct, but they may have a common endpoint.

\noindent\textbf{Minimum Liar's Vertex-Edge Domination.}\\
\emph{Input:} A graph $G$.\\
\emph{Output:} A liar's vertex-edge dominating set of minimum cardinality.

\smallskip
\noindent\textbf{Liar's Vertex-Edge Domination Decision.}\\
\emph{Input:} A graph $G$ and a nonnegative integer $k$.\\
\emph{Question:} Is $\gamma_{\mathrm{LVE}}(G)\le k$?

\begin{observation}\label{Obs:disjointliar}
	The full vertex set of every graph is a liar's vertex-edge dominating set. Isolated vertices can be omitted from a minimum set. In particular, $\gamma_{\mathrm{LVE}}(G)=0$ when $E(G)=\emptyset$.
\end{observation}
\begin{proof}
	 Each edge has two endpoints, and any two distinct edges together have at least three endpoints. These vertices belong to the required neighbourhoods. An isolated vertex belongs to no edge neighbourhood and cannot supply a witness.
\end{proof}

\begin{lemma}
	\label{lem:components}
	If $G_1,\ldots,G_s$ are the connected components of $G$, then $\gamma_{\mathrm{LVE}}(G)=\sum_{j=1}^{s}\gamma_{\mathrm{LVE}}(G_j)$.
\end{lemma}
\begin{proof}
	 Restricting any feasible set to a component preserves every condition involving edges of that component. Conversely, take a feasible set in each component and form their union. Edges in the same component satisfy both conditions. Edges in different components have disjoint witness sets, each of size at least two, so their union has at least four witnesses. The two inequalities follow.
\end{proof}

For a nonnegative integer $t$, write $\operatorname{cap}_3(t)=\min\{3,t\}$. Capping at three preserves every comparison needed in the definition. In the dynamic program, the symbol $\bot$ means that a requested configuration does not exist, whereas $\infty$ is the cost of an unattainable table entry. These symbols are not interchangeable.

\section{Distance-Hereditary Graphs}
\label{lvedh:sec:lvedh}

In this section, we give a dynamic programming algorithm for finding a minimum liar's vertex-edge dominating set of a distance-hereditary graph. The algorithm uses a binary decomposition tree and eleven coordinates recording capped witness counts. We prove that the profiles can be combined exactly under each decomposition operation, describe how to recover a minimum set, and establish an $O(n+m)$ running-time bound, where $n$ and $m$ are the numbers of vertices and edges, respectively.

We use the notation and the conventions from Section~\ref{sec:preliminaries}. In particular, an isolated vertex imposes no condition, and an edgeless graph has liar's vertex-edge domination number zero. The algorithm is based on the standard decomposition-tree framework for distance-hereditary graphs~\cite{ChangHsiehChen1997,LinKuHsu2020,MuLin2024}.

\subsection{The decomposition tree and its interface}
\label{lvedh:sec:decomp}

A decomposition-tree subgraph is supplied with a designated set of vertices called its \emph{twin set}. We write $X=\lvedhTS(H)$ for this set. The terminology refers to the interface used in the decomposition; it does not assert that all vertices of $X$ have identical neighbourhoods inside $H$.

A leaf consists of one vertex $v$ with twin set $\{v\}$. Suppose that $H_\ell$ and $H_r$ have disjoint vertex sets and twin sets $X_\ell$ and $X_r$, respectively. The three operations are defined as follows.

\begin{enumerate}
	\item In the \emph{true-twin operation}, denoted by $H_\ell\otimes H_r$, we add every edge between $X_\ell$ and $X_r$. The parent twin set is $X_\ell\cup X_r$.
	\item In the \emph{false-twin operation}, denoted by $H_\ell\odot H_r$, we add no edge between the children. The parent twin set is again $X_\ell\cup X_r$.
	\item In the \emph{attachment operation}, denoted by $H_\ell\oplus H_r$, we add every edge between $X_\ell$ and $X_r$, but the parent twin set is only $X_\ell$. The order of the children therefore matters.
\end{enumerate}

A decomposition tree is a rooted full binary tree: every internal node has exactly two children and is labelled by one of these operations. Its leaves correspond to the vertices of $G$. For a node $x$, let $H_x$ be the graph induced by the leaves below $x$, and let $X_x=\lvedhTS(H_x)$. The root is denoted by $\kappa$, so $H_\kappa=G$. Such a tree can be constructed in $O(n+m)$ time; see the decomposition-tree formulation in Mu and Lin~\cite[Lemma~2.1]{MuLin2024}. If $G$ is disconnected, construct a tree for each connected component and combine those trees using false-twin nodes. This adds only a linear number of nodes. For the empty graph, the algorithm returns the empty set directly.

For a nonempty graph, every twin set in this construction is nonempty. Nevertheless, a twin set may contain just one vertex, and either of the edge classes introduced below may be empty. These cases will be represented explicitly in the profiles.

\begin{lemma}[Interface property]
	\label{lvedh:lem:interface}
	Let $x$ be a node of the decomposition tree. For every vertex $z\in V(G)\setminus V(H_x)$, either $N_G(z)\cap V(H_x)=X_x$ or $N_G(z)\cap V(H_x)=\emptyset$.
\end{lemma}

\begin{proof}
	Follow the path from $x$ towards the root. Until the current subgraph containing $H_x$ becomes the right child of an attachment node, its twin set contains every vertex of $X_x$ and contains no other vertex of $H_x$. A true-twin operation joins this current twin set completely to the sibling twin set. A false-twin operation adds no edge. An attachment with the current subgraph on the left again joins the two current twin sets completely and retains the left twin set.
	
	If the current subgraph becomes the right child of an attachment node, the left sibling twin set is joined completely to $X_x$. At that operation, every vertex of $X_x$ leaves the retained interface. No later operation can add an edge incident with a vertex of $H_x$, because none of those vertices belongs to a later twin set. Thus an outside vertex is either joined to all of $X_x$ when its branch meets the branch containing $H_x$, or is never joined to a vertex of $H_x$. This proves the assertion.
\end{proof}

For a marked subgraph $(H,X)$, define $E^0(H)=\{uv\in E(H):u,v\notin X\}$ and $E^1(H)=\{uv\in E(H):u\in X \text{ or } v\in X\}$. We call these the \emph{internal edges} and the \emph{boundary edges}, respectively. The word internal refers to the absence of an endpoint in $X$; it does not mean that the edge is far from $X$.

At a join node, an inherited boundary edge in one child receives the whole twin set of the other child in its closed neighbourhood. A cross edge $uv$, with $u\in X_\ell$ and $v\in X_r$, has left contribution $N_{H_\ell}[u]\cup X_\ell$ and right contribution $N_{H_r}[v]\cup X_r$. These two observations explain the edge, vertex, and whole-twin-set terms in the following queries.

\subsection{Witness queries and eleven stored coordinates}
\label{lvedh:sec:queries}

We first define a query in a slightly larger family and then identify the subfamily needed by the algorithm. A query is a tuple $\rho=(a,b,c,\varepsilon)$, where $a,b,c$ are nonnegative integers satisfying $a+b+c\le 2$, and $\varepsilon\in{0,1}$. The entries request $a$ distinct internal edges, $b$ distinct boundary edges, and $c$ distinct vertices of $X$. The flag $\varepsilon$ records whether the entire set $X$ is included in the witness region.

The bound $a+b+c\le 2$ follows directly from the liar conditions. Every witness that we have to test originates either from a single edge or from a pair of distinct edges. After such a witness is restricted to the marked subgraph $(H,X)$, each original edge gives rise to at most one local object: an internal edge, a boundary edge, or an interface vertex in $X$. Thus, a witness originating from one edge produces at most one requested object, while a witness originating from two edges produces at most two. Therefore, no relevant query can require more than two objects in total, which gives $a+b+c\le 2$. The flag $\varepsilon$ is not counted in this bound, since it merely records whether the entire twin set $X$ belongs to the witness region and does not represent an additional edge-derived object.

\begin{definition}
	A \emph{realization} of $\rho$ in $(H,X)$ is a triple $\mathcal R=(F_0,F_1,Z)$, where $F_0\subseteq E^0(H)$, $F_1\subseteq E^1(H)$, and $Z\subseteq X$, with $|F_0|=a$, $|F_1|=b$, and $|Z|=c$. The associated witness region $W_H(\mathcal R,\varepsilon)$ is the union of $N_H[e]$ over $e\in F_0\cup F_1$, the union of $N_H[z]$ over $z\in Z$, and $X$ if $\varepsilon=1$.
\end{definition}

All selected edges in a realization are distinct. Vertices in $Z$ are also distinct from one another, but a vertex of $Z$ is allowed to be an endpoint of a selected boundary edge. There is no incidence or nonincidence requirement between these two kinds of objects. This freedom is needed when child realizations are combined.

Define $\lvedhcap(t)=\min\{3,t\}$ for every nonnegative integer $t$. For a selected set $S\subseteq V(H)$ and a query $\rho$, let $\mu_{H,S}(\rho)$ be the minimum of $\lvedhcap(|S\cap W_H(\mathcal R,\varepsilon)|)$ over all realizations of $\rho$. When there is no realization, set $\mu_{H,S}(\rho)=\bot$.

The values $0,1,2,3$ distinguish the witness counts relevant to the liar conditions, with $3$ meaning at least three. The value $\bot$ has a different meaning: the requested configuration does not exist. For example, a query asking for two boundary edges has value $\bot$ when the graph has fewer than two boundary edges. It must not be interpreted as a violated condition or as a numerical count.

The query family used for transitions is $\lvedhQ=\mathcal A\cup\mathcal B$, where $\mathcal A=\{(a,b,0,0):a+b\le2\}$ and $\mathcal B=\{(a,b,c,1):a+b+c\le2,\ a+b\le1\}$. The variables in these descriptions are nonnegative integers. There are six queries in $\mathcal A$ and seven in $\mathcal B$, so $|\lvedhQ|=13$. A query involving a twin vertex always has its whole-twin-set flag set. A query involving two edges always has its flag unset. We prove in Lemma~\ref{lvedh:lem:closure} that these restrictions are preserved by every transition.

\begin{lemma}[Two recoverable coordinates]
	\label{lvedh:lem:redundant}
	For every marked subgraph $(H,X)$ and every selected set $S$, we have $\mu_{H,S}(0,0,0,0)=0$ and $\mu_{H,S}(0,1,1,1)=\mu_{H,S}(0,1,0,1)$, including equality of the latter two values when they are $\bot$.
\end{lemma}

\begin{proof}
	 The empty query has the unique empty realization, whose witness region is empty. Hence $\mu_{H,S}(0,0,0,0)=0$.
	
	 For the second assertion, suppose first that a boundary edge exists. Any realization of $(0,1,1,1)$ consists of a boundary edge $e$, a vertex $x\in X$, and the whole set $X$. Its witness region is $N_H[e]\cup N_H[x]\cup X$, which contains $N_H[e]\cup X$. Therefore, $\mu_{H,S}(0,1,1,1)\ge \mu_{H,S}(0,1,0,1)$.
	
	 Conversely, let $e$ be a boundary edge attaining the minimum in $\mu_{H,S}(0,1,0,1)$. Since $e\in E^1(H)$, it has an endpoint $x\in X$. We may use this same endpoint as the vertex requested by the third coordinate of $(0,1,1,1)$. Since $x$ is an endpoint of $e$, we have $N_H[x]\subseteq N_H[e]$. Hence
	 $N_H[e]\cup N_H[x]\cup X=N_H[e]\cup X$.
	 Thus the same witness count is attained for $(0,1,1,1)$, and consequently $\mu_{H,S}(0,1,1,1)\le \mu_{H,S}(0,1,0,1)$.
	
	 Combining the two inequalities gives $\mu_{H,S}(0,1,1,1)=\mu_{H,S}(0,1,0,1)$. If no boundary edge exists, neither query has a realization, so both values are $\bot$.
\end{proof}

Let $\lvedhQs=\lvedhQ\setminus{(0,0,0,0),(0,1,1,1)}$. The \emph{stored profile} of $S$ is $\Phi_H(S)=(\mu_{H,S}(\rho))_{\rho\in\lvedhQs}$. Thus, a stored profile has eleven coordinates. Table~\ref{lvedh:tab:coordinates} gives short names for them. 

\begin{table}[htbp]
	\centering
	\caption{The eleven stored coordinates. Every count is capped at three.}
	\label{lvedh:tab:coordinates}
	\begin{tabularx}{\textwidth}{@{}clX@{}}
		\toprule
		Name & Query & Witness region being minimized\\
		\midrule
		$t$ & $(0,0,0,1)$ & The twin set $X$.\\
		$i$ & $(1,0,0,0)$ & The closed neighbourhood of one internal edge.\\
		$b$ & $(0,1,0,0)$ & The closed neighbourhood of one boundary edge.\\
		$p$ & $(2,0,0,0)$ & The union for two distinct internal edges.\\
		$q$ & $(1,1,0,0)$ & The union for an internal edge and a boundary edge.\\
		$r$ & $(0,2,0,0)$ & The union for two distinct boundary edges.\\
		$u$ & $(1,0,0,1)$ & The closed neighbourhood of an internal edge, together with $X$.\\
		$v$ & $(0,1,0,1)$ & The closed neighbourhood of a boundary edge, together with $X$.\\
		$w$ & $(0,0,1,1)$ & The closed neighbourhood of a twin vertex, together with $X$.\\
		$y$ & $(1,0,1,1)$ & The union for an internal edge and a twin vertex, together with $X$.\\
		$z$ & $(0,0,2,1)$ & The union for two distinct twin vertices, together with $X$.\\
		\bottomrule
	\end{tabularx}
\end{table}

A subscript $\ell$ or $r$ in one of these names refers to the corresponding child coordinate.

The family $\lvedhQ$ contains only those queries that can arise from the one-edge and two-edge liar conditions under the decomposition transitions. In particular, every relevant queries satisfy $a+b+c\le2$. Moreover, a query containing a twin-vertex object necessarily has $\varepsilon=1$, whereas a query containing two edge objects necessarily has $c=0$ and $\varepsilon=0$. Hence, tuples such as $(2,0,1,1)$, $(1,1,1,0)$, and $(1,1,1,1)$ cannot arise and need not be stored.


When a transition needs a coordinate in $\lvedhQ$, we extend a stored profile by assigning value zero to $(0,0,0,0)$ and assigning its $v$ coordinate to $(0,1,1,1)$. We denote the resulting thirteen-coordinate vector by $\lvedhext(\Phi)$. By Lemma~\ref{lvedh:lem:redundant}, this extension recovers the exact query values of every selected set.

For a stored profile $\Phi$, define $\lambda_H(\Phi)$ as the minimum cardinality of a set $S\subseteq V(H)$ satisfying $\Phi_H(S)=\Phi$. If no such set exists, set $\lambda_H(\Phi)=\infty$. This minimum is over all partial selected sets, not only over sets already satisfying the liar conditions in $H$. In particular, a child may have zero or one witness for a boundary edge and still participate in a feasible parent solution.

The values $\bot$ and $\infty$ are used at different levels. The first is a profile coordinate indicating an absent edge or vertex configuration. The second is a table cost indicating that no selected set realizes a specified profile. Keeping these meanings separate avoids ambiguity in the transitions.

\subsection{How a query passes to the children}
\label{lvedh:sec:templates}

Fix an internal node with children $(H_\ell,X_\ell)$ and $(H_r,X_r)$ and operation $\star\in\{\odot,\otimes,\oplus\}$. We describe every possible realization of a parent query by the origins of its objects and, when necessary, by equalities between twin-vertex symbols. There are at most two parent objects, so only a fixed number of descriptions is possible.

\bmysubsub{Origins and neighbourhood traces}

Use $L_0,L_1,R_0,R_1$ for an internal edge of the left child, a boundary edge of the left child, an internal edge of the right child, and a boundary edge of the right child, respectively. Use $C$ for a cross edge with one endpoint in each child twin set. The possible origins depend on the parent type as shown in Table~\ref{lvedh:tab:origins}. 
\emysubsub
\begin{table}[htbp]
	 \centering
	 \caption{Allowed origins of parent objects.}
	 \label{lvedh:tab:origins}
	 \begin{tabular}{@{}clll@{}}
		 \toprule
		 Operation & Internal edge & Boundary edge & Twin vertex\\
		 \midrule
		 $\odot$ & $L_0,R_0$ & $L_1,R_1$ & $X_\ell,X_r$\\
		 $\otimes$ & $L_0,R_0$ & $L_1,R_1,C$ & $X_\ell,X_r$\\
		 $\oplus$ & $L_0,R_0,R_1$ & $L_1,C$ & $X_\ell$\\
		 \bottomrule
		 \end{tabular}
 \end{table}

Under attachment operation, a right-child boundary edge becomes an internal edge of the parent because the parent twin set is $X_\ell$. This change of type is important even though the edge itself is retained.

In a child trace, write $I$ for an internal-edge object, $B$ for a boundary-edge object, and $V(h)$ for a twin-vertex object represented by $h$. A term $X_j$ means that the whole-twin-set flag is set on the side $j$. These symbols describe unions of witness regions; they are not arithmetic sums of witness counts within a child.

For a false-twin operation, an object contributes only to its own child. The symbols $L_0,L_1$ contribute $I,B$ to the left child, respectively; $R_0,R_1$ contribute $I,B$ to the right child. A parent twin vertex contributes its corresponding $V$ object on its own side. If the parent flag is one, both child flags are set because the parent twin set is $X_\ell\cup X_r$.

For a true-twin or attachment operation, the traces are given in Table~\ref{lvedh:tab:traces}. The final row is allowed only for a true-twin operation, since a parent twin vertex cannot come from the right child under attachment.

 \begin{table}[htbp]
	 \centering
	 \caption{Traces when the child twin sets are joined completely.}
	 \label{lvedh:tab:traces}
	 \begin{tabular}{@{}lll@{}}
		 \toprule
		 Parent object & Left trace & Right trace\\
		 \midrule
		 $L_0$ & $I$ & Empty\\
		 $L_1$ & $B$ & $X_r$\\
		 $R_0$ & Empty & $I$\\
		 $R_1$ & $X_\ell$ & $B$\\
		 $C=hk$, with $h\in X_\ell$, $k\in X_r$ & $V(h)$ and $X_\ell$ & $V(k)$ and $X_r$\\
		 $h\in X_\ell$ & $V(h)$ & $X_r$\\
		 $k\in X_r$ & $X_\ell$ & $V(k)$\\
		 \bottomrule
		 \end{tabular}
	 \end{table}

To justify the inherited boundary-edge row, let $e\in E^1(H_\ell)$. An endpoint of $e$ lies in $X_\ell$, so it is adjacent to every vertex of $X_r$. No endpoint of $e$ has another neighbour in $H_r$. Thus $N_H[e]\cap V(H_r)=X_r$. The corresponding internal-edge row has an empty opposite trace because neither endpoint belongs to the child twin set.

For a cross edge $hk$, the left part of its closed neighbourhood is $N_{H_\ell}[h]\cup X_\ell$: the endpoint $h$ contributes to its original closed neighbourhood and the endpoint $k$ is adjacent to all of $X_\ell$. The right part is $N_{H_r}[k]\cup X_r$. Finally, a twin vertex from one side receives precisely the opposite twin set as its new neighbours. These observations prove all rows of the table.

The parent flag is processed separately from the object traces. A flag of one sets both child flags under a true-twin operation. Under attachment, it sets only the left flag because the parent twin set is $X_\ell$. All contributions to a child flag are combined by logical disjunction: the flag is one if any contribution requires the whole child twin set.

\bmysubsub{Distinct objects and shared endpoints}

The liar condition compares distinct edges, but those edges may have a common endpoint. We must therefore distinguish the equality of vertices from the equality of edges.
\emysubsub

Suppose that two parent objects are cross edges $h_1k_1$ and $h_2k_2$. There are three permitted patterns: $h_1=h_2$ and $k_1\ne k_2$; $h_1\ne h_2$ and $k_1=k_2$; or $h_1\ne h_2$ and $k_1\ne k_2$. Equality on both sides is excluded because it would give the same edge twice. The corresponding numbers of distinct twin-vertex objects in the children are $(1,2)$, $(2,1)$, and $(2,2)$.

If a parent query contains a cross edge and a twin vertex, and that twin vertex belongs to the same side as one endpoint, the two vertices may coincide or be distinct. Both possibilities are included. If the query contains two parent twin vertices on the same side, they must be distinct. If two inherited edges come from the same child edge class, that child query requests two distinct edges of that class.

No further equality information is required. In particular, an inherited boundary edge and a twin-vertex object may meet at a vertex or may be disjoint. The parent query imposes no condition on that incidence, and the child query permits both cases. Recording an extra incidence restriction would change the query rather than refine a requirement of the problem.

\begin{definition}
	\label{lvedh:def:template}
	A \emph{template} for a parent query $\rho$ and operation $\star$ consists of an allowed origin for each parent object and an allowed equality pattern among the twin-vertex symbols on each side. Aggregate its traces to form two child queries $\rho_\ell^P$ and $\rho_r^P$. The numbers of internal- and boundary-edge objects give the first two entries of each query; the number of equivalence classes of twin-vertex symbols gives the third entry; and the accumulated whole-twin-set flag gives the fourth entry. Write $\mathcal T_\star(\rho)$ for the resulting finite family of templates.
\end{definition}

To generate this family explicitly, temporarily label the at most two parent objects. Choose their origins from Table~\ref{lvedh:tab:origins}; generate the traces; and, on a side receiving two vertex symbols, try equality and inequality whenever permitted by the preceding rules. A side receives no more than two such symbols. Finally, discard the equality-on-both-sides pattern for two cross edges. Different templates yielding the same ordered pair of child queries may be identified, since they give the same numerical term in the transition.

A syntactically allowed template may be impossible in a particular child. For example, it may request two distinct twin vertices in a singleton twin set. We do not need a separate graph search to detect this: its child query value is $\bot$.

\begin{lemma}[Closure of the reduced query family]
	\label{lvedh:lem:closure}
	For every $\rho\in\lvedhQ$, every operation $\star$, and every template $P\in\mathcal T_\star(\rho)$, both child queries belong to $\lvedhQ$.
\end{lemma}

\begin{proof}
	 Fix a parent query $\rho\in\lvedhQ$ and a template $P\in\mathcal T_\star(\rho)$. Consider either one of the two children. For this fixed child, each parent object produces at most one counted object, namely an internal-edge object, a boundary-edge object, or a twin-vertex object. A parent object may additionally set the whole-twin-set flag, but the flag is not counted as an object. Indeed, an inherited edge contributes one edge object only to the child containing that edge; any contribution to the opposite child is represented only by the whole-twin-set flag. A cross edge contributes one twin-vertex object, together with the flag, to each child, while a parent twin vertex contributes one twin-vertex object on its own side and at most the flag on the opposite side. Since every parent query in $\lvedhQ$ contains at most two objects, each child query also contains at most two objects. Thus, if a child query is written as $(a',b',c',\varepsilon')$, then $a'+b'+c'\le2$.
	
	 We next show that every child query containing a twin-vertex object has its flag set. Suppose $c'>0$. If the twin-vertex object comes from a cross edge, Table~\ref{lvedh:tab:traces} also sets the whole-twin-set flag of that child. Otherwise, the object comes from a parent twin vertex. In this case the parent query belongs to $\mathcal B$, and hence its flag is one. Under a false-twin or true-twin operation, this parent flag is inherited by both children. Under an attachment operation, every parent twin vertex lies in the left child, and the parent flag is inherited precisely by that child. Therefore $c'>0$ implies $\varepsilon'=1$.
	
	 Now suppose that the child query contains two edge objects, so $a'+b'=2$. Such edge objects can arise only from inherited parent edges lying on that same side; a cross edge produces a twin-vertex object rather than an edge object in a child. Hence the two child edge objects must come from the two parent objects. The parent query therefore contains two edge objects and belongs to $\mathcal A$, so its flag is zero. Moreover, an inherited edge does not set the whole-twin-set flag on the side containing that edge, and there is no third parent object that could set the flag. Consequently, $\varepsilon'=0$. Since the child already contains two objects, we also have $c'=0$.
	
	 It remains to identify the child query with one of the two parts of $\lvedhQ$. If $\varepsilon'=0$, then the implication $c'>0\Rightarrow\varepsilon'=1$ gives $c'=0$. Together with $a'+b'\le2$, this shows that the child query belongs to $\mathcal A$. If $\varepsilon'=1$, then the preceding argument shows that it cannot contain two edge objects, so $a'+b'\le1$; together with $a'+b'+c'\le2$, the child query belongs to $\mathcal B$. Hence both child queries lie in $\lvedhQ$, proving the claim.
\end{proof}

\bmysubsub{The merge operation and its correctness}
\label{lvedh:sec:merge}

For coordinate values, define $\alpha\boxplus\beta=\bot$ if either argument is $\bot$, and define $\alpha\boxplus\beta=\min\{3,\alpha+\beta\}$ otherwise. For a finite collection of values, $\lvedhmin$ means its smallest numerical member, ignoring all occurrences of $\bot$. If there is no numerical member, its value is $\bot$. The operation $\boxplus$ is associative and commutative, and $0$ is its numerical identity. In particular, $\bot\boxplus3=\bot$: a nonexistent configuration cannot become an existing one by adding witnesses.
\emysubsub

Given stored child profiles $\Phi_\ell,\Phi_r$, define the parent coordinate at $\rho\in\lvedhQs$ to be $\lvedhmin\{\lvedhext(\Phi_\ell)(\rho_\ell^P)\boxplus\lvedhext(\Phi_r)(\rho_r^P):P\in\mathcal T_\star(\rho)\}$. The vector of these eleven values is denoted by $\lvedhMerge_\star(\Phi_\ell,\Phi_r)$. Thus, the procedure first reconstructs the two omitted child coordinates, then evaluates the fixed template lists, and finally stores only the eleven required parent coordinates.

\begin{lemma}[Exact merge]
	\label{lvedh:lem:merge}
	Let $H=H_\ell\star H_r$, let $S_\ell\subseteq V(H_\ell)$ and $S_r\subseteq V(H_r)$, and put $S=S_\ell\cup S_r$. Then $\Phi_H(S)=\lvedhMerge_\star(\Phi_{H_\ell}(S_\ell),\Phi_{H_r}(S_r))$.
\end{lemma}

\begin{proof}
	Fix a stored parent query $\rho$. We first establish when it has a realization. Every parent realization determines origins for its objects and equality patterns for its twin-vertex symbols, and therefore determines a template. Restricting its witness region to the two children gives realizations of the associated child queries.
	
	 Conversely, suppose that a template has realizations in both children. Label their edge objects according to the chosen origins. Label their distinct twin vertices by the equivalence classes prescribed on each side. Any required cross edge exists because the join between the child twin sets is complete. Two such cross edges are distinct because equality at both endpoints was excluded. Two inherited edges of the same child type are distinct because the child query requires distinct edges; edges from different origins are automatically distinct. The parent twin vertices also satisfy the required distinctness conditions. There are no additional incidence conditions between an inherited edge and a twin vertex. Thus any pair of child realizations for this template combines into a valid parent realization.
	
	 It follows that $\rho$ has a realization if and only if some template has realizable child queries on both sides. If no such template exists, both the true parent coordinate and the merge coordinate are $\bot$. This handles all absent configurations before numerical minima are considered.
	
	 Now suppose that a parent realization exists. For a fixed template, the trace rules give exactly the intersection of the parent witness region with each child vertex set. These vertex sets are disjoint. Hence the number of selected witnesses in the parent region is the sum of the numbers in its two child regions. We use the identity $\lvedhcap(\lvedhcap(A)+\lvedhcap(B))=\lvedhcap(A+B)$ for nonnegative integers $A,B$.
	
	 Every child witness count is at least the minimum defining the corresponding child coordinate. Therefore every parent realization belonging to this template has capped count at least the capped sum of the two child minima. Taking the minimum over parent realizations shows that the merge value is no larger than the true parent value.
	
	 For the reverse inequality, choose a template with two numerical child coordinates and choose a realization attaining each of those minima. Such realizations exist because each graph is finite. As proved above, these choices can be combined independently into a valid parent realization. Its capped witness count is exactly the capped sum of the two minima. Minimizing over all templates shows that the true parent value is no larger than the merge value.
	
	 The numerical values are therefore equal whenever they exist, and their absence has already been treated. Lemma~\ref{lvedh:lem:redundant} ensures that reconstructing the omitted child coordinates does not alter any value used in this argument. Applying the result to all eleven stored queries proves the lemma.
\end{proof}

The independent combination in this proof is the reason that coordinatewise minima suffice. A general join with arbitrary missing cross edges could impose compatibility restrictions between the two minimizing choices. Here, every left twin vertex is adjacent to every right twin vertex, and the permitted equality patterns already account for the distinctness of the cross edges.

\bmysubsub{Coordinate recurrences}
\label{lvedh:subsec:recurrences}

The template construction gives the correctness proof. For direct implementation, the following lists give all eleven coordinate recurrences for each of the three operations. The symbols are those of Table~\ref{lvedh:tab:coordinates}. An unsubscripted symbol denotes a parent coordinate, and subscripts $\ell,r$ denote its child coordinates. The symbol $q$ is one coordinate name; a general query is denoted by $\rho$.
\emysubsub

These formulas update witness profiles. They do not update minimum solution sizes directly. After computing a parent profile, the dynamic program adds the two child costs and keeps the least cost for that resulting profile.

Recall that $a\boxplus b=\bot$ if either argument is $\bot$, and $a\boxplus b=\min\{3,a+b\}$ otherwise. The operator $\lvedhmin$ ignores every $\bot$ candidate and returns the least numerical candidate; it returns $\bot$ if no numerical candidate remains. In particular, $0\boxplus a=a$ also holds when $a=\bot$. All additions in the following profile recurrences are capped additions. The cost of a selected set is never capped.

The two omitted coordinates are reconstructed as in Lemma~\ref{lvedh:lem:redundant}.

\paragraph{False-twin operation.} Suppose that $H=H_\ell\odot H_r$. No edges are added between the children, and the parent twin set is $X_\ell\cup X_r$. Consequently, the recurrences are symmetric in the two children.

\begin{enumerate}
	\item $t=t_\ell\boxplus t_r$.
	\item $i=\lvedhmin\{i_\ell,\allowbreak i_r\}$.
	\item $b=\lvedhmin\{b_\ell,\allowbreak b_r\}$.
	\item $p=\lvedhmin\{i_\ell\boxplus i_r,\allowbreak p_\ell,\allowbreak p_r\}$.
	\item $q=\lvedhmin\{b_\ell\boxplus i_r,\allowbreak b_r\boxplus i_\ell,\allowbreak q_\ell,\allowbreak q_r\}$.
	\item $r=\lvedhmin\{b_\ell\boxplus b_r,\allowbreak r_\ell,\allowbreak r_r\}$.
	\item $u=\lvedhmin\{t_\ell\boxplus u_r,\allowbreak t_r\boxplus u_\ell\}$.
	\item $v=\lvedhmin\{t_\ell\boxplus v_r,\allowbreak t_r\boxplus v_\ell\}$.
	\item $w=\lvedhmin\{t_\ell\boxplus w_r,\allowbreak t_r\boxplus w_\ell\}$.
	\item $y=\lvedhmin\{t_\ell\boxplus y_r,\allowbreak t_r\boxplus y_\ell,\allowbreak u_\ell\boxplus w_r,\allowbreak u_r\boxplus w_\ell\}$.
	\item $z=\lvedhmin\{t_\ell\boxplus z_r,\allowbreak t_r\boxplus z_\ell,\allowbreak w_\ell\boxplus w_r\}$.
\end{enumerate}

\paragraph{True-twin operation.} Suppose that $H=H_\ell\otimes H_r$. The operation adds every edge between $X_\ell$ and $X_r$, and the parent twin set is $X_\ell\cup X_r$. An inherited boundary edge acquires the whole opposite twin set in its closed neighbourhood. A cross edge contributes one flagged twin-vertex query in each child.

\begin{enumerate}
	\item $t=t_\ell\boxplus t_r$.
	\item $i=\lvedhmin\{i_\ell,\allowbreak i_r\}$.
	\item $b=\lvedhmin\{b_\ell\boxplus t_r,\allowbreak b_r\boxplus t_\ell,\allowbreak w_\ell\boxplus w_r\}$.
	\item $p=\lvedhmin\{i_\ell\boxplus i_r,\allowbreak p_\ell,\allowbreak p_r\}$.
	\item $q=\lvedhmin\{b_\ell\boxplus u_r,\allowbreak b_r\boxplus u_\ell,\allowbreak q_\ell\boxplus t_r,\allowbreak q_r\boxplus t_\ell,\allowbreak w_\ell\boxplus y_r,\allowbreak w_r\boxplus y_\ell\}$.
	\item $r=\lvedhmin\{r_\ell\boxplus t_r,\allowbreak r_r\boxplus t_\ell,\allowbreak v_\ell\boxplus v_r,\allowbreak v_\ell\boxplus w_r,\allowbreak v_r\boxplus w_\ell,\allowbreak w_\ell\boxplus z_r,\allowbreak w_r\boxplus z_\ell,\allowbreak z_\ell\boxplus z_r\}$.
	\item $u=\lvedhmin\{t_\ell\boxplus u_r,\allowbreak t_r\boxplus u_\ell\}$.
	\item $v=\lvedhmin\{t_\ell\boxplus v_r,\allowbreak t_r\boxplus v_\ell,\allowbreak w_\ell\boxplus w_r\}$.
	\item $w=\lvedhmin\{t_\ell\boxplus w_r,\allowbreak t_r\boxplus w_\ell\}$.
	\item $y=\lvedhmin\{t_\ell\boxplus y_r,\allowbreak t_r\boxplus y_\ell,\allowbreak u_\ell\boxplus w_r,\allowbreak u_r\boxplus w_\ell\}$.
	\item $z=\lvedhmin\{t_\ell\boxplus z_r,\allowbreak t_r\boxplus z_\ell,\allowbreak w_\ell\boxplus w_r\}$.
\end{enumerate}

\paragraph{Attachment operation.} Suppose that $H=H_\ell\oplus H_r$. The operation adds every edge between $X_\ell$ and $X_r$, but retains only $X_\ell$ as the parent twin set. Thus, a boundary edge of the right child becomes an internal edge of the parent. This is why the following recurrences are asymmetric.

\begin{enumerate}
	\item $t=t_\ell$.
	\item $i=\lvedhmin\{b_r\boxplus t_\ell,\allowbreak i_\ell,\allowbreak i_r\}$.
	\item $b=\lvedhmin\{b_\ell\boxplus t_r,\allowbreak w_\ell\boxplus w_r\}$.
	\item $p=\lvedhmin\{b_r\boxplus u_\ell,\allowbreak i_\ell\boxplus i_r,\allowbreak p_\ell,\allowbreak p_r,\allowbreak q_r\boxplus t_\ell,\allowbreak r_r\boxplus t_\ell\}$.
	\item $q=\lvedhmin\{b_\ell\boxplus u_r,\allowbreak q_\ell\boxplus t_r,\allowbreak v_\ell\boxplus v_r,\allowbreak v_r\boxplus w_\ell,\allowbreak w_\ell\boxplus y_r,\allowbreak w_r\boxplus y_\ell\}$.
	\item $r=\lvedhmin\{r_\ell\boxplus t_r,\allowbreak v_\ell\boxplus w_r,\allowbreak w_\ell\boxplus z_r,\allowbreak w_r\boxplus z_\ell,\allowbreak z_\ell\boxplus z_r\}$.
	\item $u=\lvedhmin\{b_r\boxplus t_\ell,\allowbreak i_r\boxplus t_\ell,\allowbreak u_\ell\}$.
	\item $v=\lvedhmin\{t_r\boxplus v_\ell,\allowbreak w_\ell\boxplus w_r\}$.
	\item $w=t_r\boxplus w_\ell$.
	\item $y=\lvedhmin\{t_r\boxplus y_\ell,\allowbreak u_r\boxplus w_\ell,\allowbreak v_r\boxplus w_\ell\}$.
	\item $z=t_r\boxplus z_\ell$.
\end{enumerate}

 For the true-twin and attachment operations, a pair of distinct cross edges can share its left endpoint, share its right endpoint, or have distinct endpoints on both sides. These possibilities give the candidates $w_\ell\boxplus z_r$, $z_\ell\boxplus w_r$, and $z_\ell\boxplus z_r$ in the recurrence for $r$. The candidate $w_\ell\boxplus w_r$ is absent from that recurrence because coincident endpoints on both sides would describe the same edge twice. This distinction is required by the liar condition, which concerns two distinct edges.

\paragraph{Interpretation of the recurrences.}
 Every candidate corresponds to a possible location of the queried objects in the two children. For example, in the attachment recurrence for $p$, the candidate $t_\ell\boxplus r_r$ corresponds to two distinct boundary edges of the right child. Both edges become internal in the parent, and their combined neighbourhood contains the whole left twin set. The candidate $u_\ell\boxplus b_r$ corresponds to one internal edge of the left child and one boundary edge of the right child. In the attachment recurrence for $q$, the candidate $w_\ell\boxplus v_r$ corresponds to a cross edge and an inherited right boundary edge. The right child then asks for a boundary edge, a twin vertex, and its whole twin set; the identity $\mu(0,1,1,1)=v$ gives the stated term.

 The listed candidates are obtained by exhausting the admissible origin and endpoint-equality patterns in the template rule. Terms that coincide after applying the two coordinate identities have been listed only once. No candidate has been discarded by treating $\bot$ as the numerical value $3$ or by assuming that a partial selected set already satisfies the liar conditions inside a child.

\subsection{Dynamic programming, acceptance, and reconstruction}
\label{lvedh:sec:dp}

At every node $x$, the table entry $\widehat\lambda_x(\Phi)$ records the smallest cardinality computed for a selected set with stored profile $\Phi$. The entries not attained are assigned cost $\infty$.

\bmysubsub{Initialization}

At a leaf $x$ corresponding to a vertex $h$, there are two possible selected sets: the empty set and $\{h\}$. For the empty set, the coordinates $t$ and $w$ are zero. For $\{h\}$, they are one. In both cases, the other nine coordinates are $\bot$: every one of them requires an edge or two distinct twin vertices. Initialize these two profiles with costs zero and one, respectively. All other costs are $\infty$.
\emysubsub

This initialization deliberately permits the empty selected set. A leaf has no edge, and a later join may supply witnesses from another child. Requiring a leaf or any other child to satisfy a parent constraint prematurely would discard valid solutions.

\bmysubsub{Transition and accepting profiles}

Let $x$ have children $x_\ell,x_r$ and operation $\star$. For each pair of finite child entries, compute $\Phi=\lvedhMerge_\star(\Phi_\ell,\Phi_r)$ and update the parent entry with candidate cost $\widehat\lambda_{x_\ell}(\Phi_\ell)+\widehat\lambda_{x_r}(\Phi_r)$. Equivalently, $\widehat\lambda_x(\Phi)$ is the minimum of these sums over all child profile pairs whose merge is $\Phi$. If no pair has this merge, the parent cost is $\infty$.
\emysubsub

Only at the root do we require the whole selected set to satisfy both liar conditions. In the short notation of Table~\ref{lvedh:tab:coordinates}, a root profile is \emph{accepting} if $i,b\in\{\bot,2,3\}$ and $p,q,r\in\{\bot,3\}$. The coordinates $i,b$ cover all individual edges. The coordinates $p,q,r$ cover, respectively, two internal edges, one edge of each type, and two boundary edges. A value $\bot$ is allowed because the corresponding class of configurations may be empty.

The answer is the minimum cost of an accepting root profile. For example, a single-edge graph requires two selected vertices but has no pair of distinct edges. Its pair coordinates are $\bot$, so it is accepted correctly. An edgeless graph accepts the empty selected set.
The pseudocode of the Algorithm~\ref{lvedh:alg:dp} is provided below.

 \begin{algorithm}[htbp]
	 \caption{Minimum liar's vertex-edge domination on a distance-hereditary graph}
	 \label{lvedh:alg:dp}
	 \DontPrintSemicolon
	 \KwIn{A distance-hereditary graph $G$}
	 \KwOut{A minimum liar's vertex-edge dominating set of $G$}
	 \If{$V(G)=\emptyset$}{\Return{$\emptyset$}}
	 Construct a decomposition tree $T$ with root $\kappa$\;
	 \ForEach{leaf $x$ corresponding to a vertex $h$}{
		 Initialize its two profiles with the costs of $\emptyset$ and $\{h\}$\;
		 }
	 \ForEach{internal node $x$ in postorder}{
		 Let $x_\ell,x_r$ be its children and $\star$ its operation\;
		 Initialize the parent table with cost $\infty$ for every profile\;
		 \ForEach{pair of finite child entries $(\Phi_\ell,\Phi_r)$}{
			 Compute $\Phi\gets\lvedhMerge_\star(\Phi_\ell,\Phi_r)$\;
			 Set $d\gets\widehat\lambda_{x_\ell}(\Phi_\ell)+\widehat\lambda_{x_r}(\Phi_r)$\;
			 \If{$d<\widehat\lambda_x(\Phi)$}{
				 Set $\widehat\lambda_x(\Phi)\gets d$\;
				 Store $(\Phi_\ell,\Phi_r)$ as the choice for this entry\;
				 }
			 }
		 }
	 Choose a minimum-cost accepting profile at $\kappa$\;
	 Follow the stored choices to the leaves\;
	 \Return{the vertices whose leaf choices are the selected singleton sets}\;
	 \end{algorithm}

\begin{lemma}[Table invariant]
	\label{lvedh:lem:dp}
	For every node $x$ and every stored profile $\Phi$, the computed value $\widehat\lambda_x(\Phi)$ equals $\lambda_{H_x}(\Phi)$.
\end{lemma}

\begin{proof}
	 We use induction on the decomposition tree. At a leaf, the initialization considers every subset of the one-vertex graph and assigns its correct cost and profile. Thus the invariant holds at every leaf.
	
	 Consider an internal node and assume that the invariant holds at both children. Every selected set $S\subseteq V(H_x)$ has the unique restrictions $S_\ell=S\cap V(H_{x_\ell})$ and $S_r=S\cap V(H_{x_r})$. Their cardinalities add, because the child vertex sets are disjoint. By Lemma~\ref{lvedh:lem:merge}, their stored profiles merge to the stored profile of $S$. The child tables contain sets of no greater cost realizing those same profiles. Their union has the same parent profile, again by the exact merge lemma. Therefore the transition computes a cost no larger than the size of any set realizing that parent profile.
	
	 Conversely, every finite candidate in the transition comes from two finite child entries. By the induction hypothesis, sets attaining those child costs exist. Their union has exactly the candidate cost and, by Lemma~\ref{lvedh:lem:merge}, exactly the computed parent profile. Hence the transition cannot produce a cost smaller than the minimum cardinality of a set realizing that profile. The two inequalities prove the invariant at the parent.
\end{proof}

\begin{theorem}
	\label{lvedh:thm:correct}
	Algorithm~\ref{lvedh:alg:dp} returns a minimum liar's vertex-edge dominating set of every distance-hereditary graph.
\end{theorem}

\begin{proof}
	 At the root, the internal and boundary edge classes partition $E(G)$. Thus every edge has at least two selected witnesses exactly when each existing coordinate among $i,b$ has value at least two. Every pair of distinct edges belongs to exactly one of the three pair classes represented by $p,q,r$. All such pairs have at least three selected witnesses exactly when each existing pair coordinate is three. Therefore the accepting profiles are precisely those realized by liar's vertex-edge dominating sets.
	
	 By Lemma~\ref{lvedh:lem:dp}, the cost of each root profile is the smallest size of a set realizing it. Taking the minimum over accepting profiles gives $\lvedhgamma(G)$. At least one accepting profile exists because the full vertex set is feasible. Following a stored pair of child profiles preserves the recorded cost and parent profile at every internal node. At a leaf, the recorded choice specifies whether its vertex is selected. The recovered set therefore attains the computed minimum. The empty graph is handled by the initial return.
\end{proof}

\subsection{Running time and implementation details}
\label{lvedh:sec:time}

Each node of the decomposition tree stores at most $C = 4^{11}$ distinct profiles because an existence mask (which coordinates are $\bot$) is the same for all profiles at that node, leaving only 11 numerical coordinates taking values in $\{0,1,2,3\}$; this mask can be fixed from the first realized profile without scanning an intermediate graph. Profiles are encoded in base four with a dummy digit for absent configurations, enabling constant-time table access via arrays indexed by profile encodings. Merge operations use a constant number of precomputed templates (at most 36 raw templates per query, hence constantly many valid ones), and each merge performs only a fixed number of capped additions, comparisons, and minima over 13 child query types and 11 parent coordinates, without enumerating vertices or edges. With at most $C^2$ child-profile pairs per internal node, the work per node is constant; leaf initialization and reconstruction are also constant per leaf, giving $O(n)$ DP time on the $n$ leaves and $n-1$ internal nodes. Under the word-RAM model with $O(\log(n+2))$-bit words, table operations are constant time, the total space is $O(Cn)$ plus the input, and since the decomposition tree is built in $O(n+m)$, the overall running time is $O(C^2 n + m) = O(n+m)$, i.e., linear in the size of the graph. 

 There are eleven stored coordinates, each taking a value from $\{\bot,0,1,2,3\}$. Thus, a universal upper bound on the number of formal profile vectors is $5^{11}$. A sharper bound can be obtained at each fixed node. Indeed, whether a coordinate is equal to $\bot$ depends only on whether the corresponding configuration exists in $(H_x,X_x)$, and not on the particular selected set. Therefore, all profiles realized at the same node have the same set of coordinates equal to $\bot$. Once this existence mask is fixed, every remaining coordinate has one of the four numerical values $0,1,2,3$. Hence the number of distinct profiles that can occur at a node is at most $C=4^{11}$.

 The existence mask needs to be determined only once for each node. It can be obtained from any realized profile at that node, because all realized profiles have the same mask. At an internal node, both child tables contain at least one finite entry, and hence the first valid merge already determines a realized parent profile and therefore its existence mask. Thus, there is no need to construct or scan the intermediate graph solely for determining the mask.

 For implementation, the numerical coordinates of a profile may be encoded in base four, with a fixed dummy digit used at positions corresponding to absent configurations. The existence mask stored for the node distinguishes such an absent position from a present coordinate whose numerical value is zero. Since $C$ is an absolute constant, the dynamic-programming table associated with a node can be represented by an array indexed by profile encodings, giving constant-time access to individual entries.

 The template families used in the merge operations are independent of the input graph and can therefore be generated in advance. A parent query contains at most two objects. Each object has only a constant number of possible origins, and on each child side there are at most two vertex symbols for which an equality decision may be required. More precisely, each object has at most three possible origins and each child side gives at most two equality possibilities. Consequently, before eliminating invalid patterns, there are at most $3^2\cdot 2^2=36$ raw templates for any fixed query. Hence every query has only a constant number of valid templates.

 For a fixed pair of child profiles, evaluating a merge therefore requires only a constant amount of work. It consists of a fixed number of capped additions, comparisons, and minimum operations involving the thirteen available child query types and the eleven stored parent coordinates. In particular, the computation of the parent profile does not enumerate vertices, edges, pairs of edges, or selected subsets of $H_x$.

 At an internal node, each child table contains at most $C$ profiles. Hence at most $C^2$ pairs of child profiles have to be considered. Since $C=4^{11}$ is a constant independent of the input graph, the total work at each internal node is constant. A binary decomposition tree of a graph with $n\geq 1$ vertices has $n$ leaves and $n-1$ internal nodes. Leaf initialization takes constant time per leaf, and the information required for reconstructing an optimal liar's vertex-edge dominating set can be stored while evaluating the corresponding minimum transitions. Thus reconstruction also takes $O(n)$ time.

 We use the standard word-RAM model with words of $O(\log(n+2))$ bits. Profile indices have fixed size, and every finite cost is an integer between zero and $n$, so the table operations take constant time in this model. Storing all tables and reconstruction pointers takes $O(Cn)$ auxiliary space, in addition to the input graph.

 The decomposition tree of a distance-hereditary graph can be constructed in $O(n+m)$ time. Combining the decomposition step with the dynamic program, the total running time is $O(C^2n+m)$. Since $C=4^{11}$ is an absolute constant, this simplifies to $O(n+m)$. Therefore, the algorithm computes a minimum liar's vertex-edge dominating set of a distance-hereditary graph in linear time.

\begin{theorem}
	\label{lvedh:thm:time}
	Given a distance-hereditary graph with $n$ vertices and $m$ edges, a minimum liar's vertex-edge dominating set can be found in $O(n+m)$ time. Given its decomposition tree, the dynamic program takes $O(n)$ time. These bounds have a fixed but large constant.
\end{theorem}

The profile bound is independent of the input size but large. The running-time result is therefore a theoretical linear-time bound. An implementation may store only profiles that actually occur.

\section{NP-completeness on chordal bipartite graphs}
\label{sec:hardness}

We prove that the decision version of liar's vertex-edge domination is NP-complete on this class. Our reduction is from \textsc{Dominating Set}, which is NP-complete on chordal bipartite graphs~\cite{MullerBrandstadt1987}. An instance consists of a graph $G$ and a nonnegative integer $k$, and asks whether $G$ has a set $D$ of at most $k$ vertices such that $N_G[v]\cap D\ne\emptyset$ for every $v\in V(G)$. We write $\gamma(G)$ for the minimum size of a dominating set.

\subsection{The construction}
\label{subsec:hardness-construction}

\begin{figure}[h]
	\centering
	\begin{tikzpicture}[
		vertex/.style={circle,draw,minimum size=6mm,inner sep=1pt},
		chosen/.style={vertex,fill=gray!25},
		every node/.style={font=\small},
		line width=.7pt]
		\node[vertex] (v) at (0,0) {$v_i$};
		\node[vertex] (a) at (0,1.3) {$a_i$};
		\node[chosen] (x) at (1.65,0) {$x_i$};
		\node[chosen] (y) at (3.3,0) {$y_i$};
		\node[chosen] (b) at (4.8,.85) {$b_i$};
		\node[vertex] (c) at (4.8,-.85) {$c_i$};
		\draw (v)--(a) (v)--(x)--(y)--(b) (y)--(c);
		\draw[dashed] (v)--(-1.1,.55);
		\draw[dashed] (v)--(-1.1,-.55);
		\node[align=center] at (-1.65,0) {original\\neighbours};
	\end{tikzpicture}
	\caption{The tree attached to each original vertex $v_i$. Dashed segments represent existing edges of $G$. The shaded vertices $x_i,y_i,b_i$ form the three selected vertices used in the forward direction. The edge $v_i a_i$ tests whether $v_i$ is dominated in the original graph.}
	\label{fig:hardness-gadget}
\end{figure}
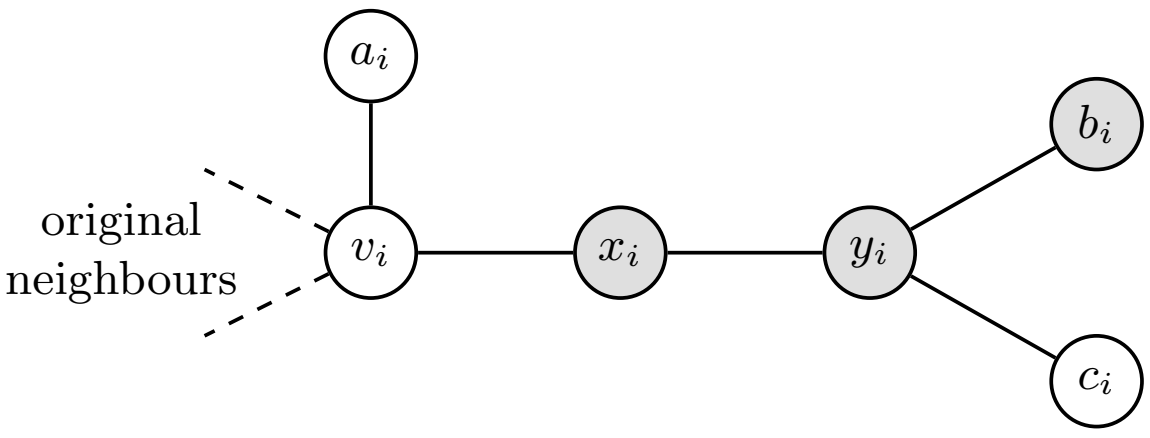

Let $(G,k)$ be an instance of \textsc{Dominating Set}, where $G$ is chordal bipartite and $V(G)=\{v_1,\ldots,v_n\}$. For each $v_i$, introduce five new vertices $a_i,x_i,y_i,b_i,c_i$ and add the edges $v_i a_i$, $v_i x_i$, $x_i y_i$, $y_i b_i$, and $y_i c_i$. There are no other new edges. Denote the resulting graph by $G'$ and set $k'=k+3n$. Figure~\ref{fig:hardness-gadget} shows the tree attached at $v_i$.

The construction introduces $5n$ vertices and $5n$ edges, so $|V(G')|=6n$ and $|E(G')|=|E(G)|+5n$. Each new edge is a bridge. Consequently, every cycle of $G'$ lies entirely in $G$. The bipartition of $G$ also extends to each attached tree. Thus, $G'$ is chordal bipartite, and the construction takes $O(n+|E(G)|)$ time.

The two leaf edges $y_i b_i$ and $y_i c_i$ have the same closed edge neighbourhood, namely $Q_i=\{x_i,y_i,b_i,c_i\}$. Since these edges are distinct, the condition for a pair of edges forces every liar's vertex-edge dominating set to contain at least three vertices of $Q_i$. The sets $Q_1,\ldots,Q_n$ are pairwise disjoint. The remaining leaf edge $v_i a_i$ has closed edge neighbourhood $N_{G'}[v_i a_i]=N_G[v_i]\cup\{a_i,x_i\}$. These two observations give the exact relation between the optimum values.

\begin{lemma}
	\label{lem:hardness-equality}
	For the graph $G'$ constructed above, $\lvedhgamma(G')=\gamma(G)+3n$.
\end{lemma}

\begin{proof}
	
	Let $D$ be a dominating set of $G$ and put $L=D\cup\bigcup_{i=1}^n\{x_i,y_i,b_i\}$. Then $|L|=|D|+3n$. We first verify the condition for individual edges.
	
	 For the edge $v_i a_i$, the set $L\cap N_{G'}[v_i a_i]$ contains $x_i$ and at least one vertex of $D\cap N_G[v_i]$, so it has size at least two. Every other edge has at least three selected vertices in its closed edge neighbourhood. Indeed, $N_{G'}[v_i x_i]$ contains $x_i$, $y_i$, and a vertex of $D\cap N_G[v_i]$. Each of the neighbourhoods $N_{G'}[x_i y_i]$, $N_{G'}[y_i b_i]$, and $N_{G'}[y_i c_i]$ contains $x_i,y_i,b_i$. Finally, if $v_i v_j\in E(G)$, then $N_{G'}[v_i v_j]$ contains $x_i$, $x_j$, and a vertex of $D\cap N_G[v_i]$. In each case the three specified vertices are distinct.
	
	 It remains to check pairs of distinct edges. If at least one edge is not of the form $v_i a_i$, its neighbourhood already contains three selected vertices. Otherwise the two edges are $v_i a_i$ and $v_j a_j$ with $i\ne j$. The union of their neighbourhoods contains the distinct selected vertices $x_i$, $x_j$, and any vertex of $D\cap N_G[v_i]$. Thus the condition for pairs also holds, and $L$ is a liar's vertex-edge dominating set of $G'$. Choosing $D$ minimum gives $\lvedhgamma(G')\le\gamma(G)+3n$.
	
	 Conversely, let $L$ be any liar's vertex-edge dominating set of $G'$. The pair of edges $y_i b_i,y_i c_i$ forces $|L\cap Q_i|\ge3$ for every $i$. Let $B=L\cap V(G)$, let $A=\{i:a_i\in L\}$, and define $D=B\cup\{v_i:i\in A\}$. The vertex set of $G'$ is the disjoint union of $V(G)$, $\{a_1,\ldots,a_n\}$, and $Q_1,\ldots,Q_n$. Therefore $|D|\le |B|+|A|=|L|-\sum_{i=1}^n|L\cap Q_i|\le |L|-3n$.
	
	 We show that $D$ dominates $G$. Fix $v_i$. If $B\cap N_G[v_i]\ne\emptyset$, then $v_i$ is already dominated by $B\subseteq D$. Otherwise, the equality $N_{G'}[v_i a_i]=N_G[v_i]\cup\{a_i,x_i\}$ and the requirement $|L\cap N_{G'}[v_i a_i]|\ge2$ force both $a_i$ and $x_i$ to belong to $L$. In particular, $i\in A$ and $v_i\in D$, so $v_i$ is again dominated. Hence $D$ is a dominating set, and $\gamma(G)\le |D|\le |L|-3n$. Taking a minimum set $L$ proves the reverse inequality.
\end{proof}

\begin{theorem}
	\label{thm:hardness}
	The decision version of liar's vertex-edge domination is NP-complete on chordal bipartite graphs.
\end{theorem}

\begin{proof}
	 The problem belongs to NP: for a proposed set $L$, its cardinality and the two defining conditions can be checked by examining all edges and all pairs of distinct edges in polynomial time. Given an instance $(G,k)$ of \textsc{Dominating Set} on chordal bipartite graphs, construct $(G',k+3n)$ as above. The graph $G'$ is chordal bipartite, and Lemma~\ref{lem:hardness-equality} shows that $\gamma(G)\le k$ if and only if $\lvedhgamma(G')\le k+3n$. Since the construction is polynomial and \textsc{Dominating Set} is NP-complete on chordal bipartite graphs, the result follows.
\end{proof}

\section{Conclusion}
\label{sec:conclusion}

We have established a linear-time algorithm for minimum liar's vertex-edge domination on distance-hereditary graphs and NP-completeness on chordal bipartite graphs. The algorithm uses eleven capped witness counts. Its correctness follows from an exact description of how the neighbourhoods of one or two edges intersect the children of a decomposition node. This description also handles pairs of cross edges with a common endpoint. The hardness construction uses only the tree attachments and gives the exact relation $\gamma_{\mathrm{LVE}}(G')=3|V(G)|+\gamma(G)$.

The main algorithmic question left by our construction is whether the state space can be reduced substantially. The bound $4^{11}$ establishes linear asymptotic running time, but it is too large to suggest an efficient implementation on its own. Relations among the coordinates or a different representation of the interface may lead to a smaller collection of states. It would also be useful to determine which further graph classes admit explicit polynomial-time algorithms and to study approximation or parameterized algorithms on chordal bipartite graphs.

\bibliographystyle{splncs04}
\bibliography{LVE_ref}
\end{document}